\documentclass[aps,physrev,reprint,groupedaddress]{revtex4-2}

\usepackage[dvipdfmx]{graphicx}
\usepackage{color}
\usepackage{soul}

\begin{document}


\title{Precursor elastic softening and electrostrictive coupling in cubic BaTiO$_3$}


\author{Kanta Adachi}
\email{adachi@mech.eng.osaka-u.ac.jp}
\affiliation{Graduate School of Engineering, The University of Osaka, 2-1 Yamadaoka, Suita, Osaka 565-0871, Japan}

\author{Seiji Sakaguchi}
\affiliation{Graduate School of Engineering, The University of Osaka, 2-1 Yamadaoka, Suita, Osaka 565-0871, Japan}

\author{Nobutomo Nakamura}
\affiliation{Graduate School of Engineering, The University of Osaka, 2-1 Yamadaoka, Suita, Osaka 565-0871, Japan}


\date{\today}

\begin{abstract}
Precursor elastic softening associated with the ferroelectric phase transition in a single crystal of BaTiO$_3$ was investigated using resonant ultrasound spectroscopy at 434--1248~K. By extending the measurements to high temperatures, linear backgrounds were experimentally established for all three independent elastic constants of cubic BaTiO$_3$; hence, the magnitude of precursor softening could be quantified. All elastic constants exhibit similar degrees of relative softening below a common onset temperature of $\sim$1100~K, but their temperature dependence diverges near the ferroelectric transition. Among the elastic constants, the shear elastic constant $(C_{11}-C_{12})/2$ exhibits the most pronounced softening, whereas $C_{44}$ undergoes comparatively small softening. In contrast to the other elastic constants, the magnitude of the relative softening of $C_{12}$ reaches a maximum at $\sim$530~K and decreases with a further decrease in temperature. The anisotropy of precursor softening, along with the preferential increase in acoustic loss for resonance modes dominated by $(C_{11}-C_{12})/2$, provides evidence that electrostrictive coupling strongly affects polarization fluctuations. The present measurements reveal that precursor elastic softening extends over a much wider temperature interval than previously recognized and highlight the importance of differences in the electrostrictive coupling coefficients in accounting for the observed anisotropy of precursor softening.
\end{abstract}


\maketitle

\section{Introduction}
With decreasing temperature, BaTiO$_3$ undergoes a first-order ferroelectric phase transition from $Pm\bar{3}m$ to $P4mm$ at ambient pressure. The low-temperature ferroelectric and cubic paraelectric phases both feature local off-centering of the Ti ions \cite{Comes1968,Ko2011,Senn2016,Zhao2022,Zhang2025}. Substantial evidence supports the existence of polar nanoclusters arising from spatially correlated polar displacements in the cubic paraelectric phase, despite the centrosymmetric nature of the average structure \cite{Pasciak2010,Aktas2013,Bencan2021,Zhang2025}. Local polarization precedes the ferroelectric transition, associated with anomalies in a range of physical properties \cite{Burns1982,Ko2008,Salje2013,Moya2013,Oh2018,Lu2024}. The nature of the local polarization and its evolution with temperature are thus of fundamental importance for understanding the physical properties of cubic-phase BaTiO$_3$.

The local structure of BaTiO$_3$ is generally described in terms of displacement of the Ti ions from their ideal cubic positions along equivalent $\langle 111\rangle$ directions and changes in the spatial correlations of these displacements \cite{Comes1968,Zhang2025}. Neutron pair distribution function analyses has provided evidence of local rhombohedral-like distortions in both the ferroelectric and paraelectric phases \cite{Senn2016}, and NMR measurements have also indicated local tetragonal distortions in the cubic phase \cite{Zalar2003,Zalar2005}. More recently, atomic-resolution scanning transmission electron microscopy revealed polar nanoclusters ($\sim$2--4 nm) across the paraelectric phases of BaTiO$_3$ and (Ba, Sr)TiO$_3$, with local distortions of lower symmetry than those characteristic of the ferroelectric phases \cite{Bencan2021}. In situ analyses of the ferroelectric transition in BaTiO$_3$ provided further evidence of local $\langle 111\rangle$ displacement of the Ti ions and revealed changes in the spatial correlations of the ions during the transition \cite{Zhang2025}. Although different descriptions of the local structure have emerged from these studies, a simple cubic structural model with Ti ions at the centers of the corresponding oxygen octahedra cannot adequately account for the local structure of BaTiO$_3$ in the paraelectric phase. The symmetry, spatial correlations, and dynamics of the local polar displacements influence the physical properties of cubic-phase BaTiO$_3$.

Elastic anomalies associated with phase transitions provide a sensitive probe for evaluating coupling between strain and the order parameter \cite{Carpenter1998,Carpenter2006,Carpenter2015,Adachi2024}. The ferroelectric transition in BaTiO$_3$ is an improper ferroelastic transition in which polarization is the primary order parameter. Bilinear coupling of strain with polarization is forbidden by the symmetry of the cubic phase, whereas electrostrictive coupling, which is linear in strain and quadratic in polarization, is allowed. Consequently, polarization fluctuations can engender elastic anomalies within the stability field of the cubic phase, even in the absence of macroscopic polarization \cite{Carpenter1998,Onuki2026}. Brillouin scattering provided evidence of substantial precursor elastic softening, accompanied by an increase in acoustic loss in BaTiO$_3$, attributed to polarization fluctuations associated with polar nanoclusters \cite{Ko2008,Ko2011}. Resonant ultrasound spectroscopy (RUS) also demonstrated precursor elastic softening in single crystals and ceramics of BaTiO$_3$ \cite{Salje2013}. Measurements of all three independent elastic constants of cubic BaTiO$_3$ over the temperature interval between the ferroelectric transition temperature ($T_{\rm c}\sim404$~K) and 673~K revealed pronounced anisotropy of precursor softening \cite{Lee2019}. The shear elastic constant, $(C_{11}-C_{12})/2$, which relates to tetragonal or orthorhombic shear strains, undergoes substantial softening as the temperature decreases, whereas $C_{44}$ varies minimally, related to rhombohedral shear strain. This anisotropy has been interpreted in terms of the local tetragonal instability of the polar nanoclusters and the associated anisotropy of polarization fluctuations \cite{Ko2012,Oh2018,Lee2019}.

A systematic study of precursor elastic softening in Ba$_{1-x}$Sr$_x$TiO$_3$ demonstrated that, in the Ba-rich compositions, precursor softening extends to temperatures substantially higher than those commonly associated with the development of polar nanoclusters \cite{Cordero2023}. However, the three independent elastic constants of cubic BaTiO$_3$ have been measured over relatively limited temperature intervals \cite{Lee2019}, making it difficult to establish the high-temperature linear background for each elastic constant. Therefore, the magnitude of precursor softening of the individual elastic constants and the temperature at which this phenomenon first becomes detectable are not well established. The origin of the pronounced anisotropy of precursor softening also warrants further consideration. Based on Ginzburg--Landau theory, Onuki \cite{Onuki2026} recently demonstrated that both the magnitude and sign of elastic anomalies arising from the coupling of strain with polarization fluctuations in cubic BaTiO$_3$ depend on the electrostrictive coupling coefficients. The relative magnitude of the elastic anomalies may thus reflect the nature of the polarization fluctuations and differences in the electrostrictive coupling coefficients.

In the present study, RUS was used to determine all three independent elastic constants of cubic BaTiO$_3$ over a wide temperature interval, 434--1248~K, along with the acoustic loss associated with individual resonances. By extending the measurements to high temperatures, the linear background for each elastic constant could be experimentally established, allowing us to quantify the magnitude of precursor softening. Deviations from the linear backgrounds become detectable at essentially the same temperature, $\sim$1100~K, for all elastic constants, but the anisotropy of precursor softening became increasingly pronounced as the temperature decreased. The relative magnitude of the elastic anomalies and the associated variations in acoustic loss are consistent with electrostrictive coupling as a major mechanism for precursor softening. The results demonstrate that precursor elastic softening in BaTiO$_3$ extends over a substantially wider temperature interval than previously recognized and highlight the role of electrostrictive coupling in determining the relative magnitude of the elastic anomalies.

\section{Experimental details}
A single crystal of BaTiO$_3$ with a rectangular parallelepiped shape having faces parallel to the cubic \{100\} planes was used for the RUS measurements. The sample dimensions at room temperature were $5.067 \times 4.081 \times 3.133$~mm$^3$, and the density calculated from its mass and dimensions was 5978~kg/m$^3$. To analyze the resonance mode shapes using a laser Doppler interferometer (LDI), one of the two largest faces was polished to a mirror finish. The crystal was not poled; hence it is expected to contain multiple ferroelectric domains at room temperature.

Details of the RUS technique are presented elsewhere \cite{Migliori1993,Maynard1996,Leisure2017,Balakirev2019,Torres2022}. The high-temperature RUS apparatus was similar to that described previously \cite{Adachi2022}. The sample was placed on a tripod consisting of two needle-shaped fused silica buffer rods, each with a piezoelectric transducer attached to its lower end, and a type-R thermocouple with a spot-welded junction. Acoustic coupling between the sample and the buffer rods was provided solely by the weight of the sample, minimizing departure from free-surface boundary conditions \cite{Ogi2002a,Adachi2018,Adachi2019,Adachi2021}. Resonance spectra were acquired in the frequency range 200--1200~kHz by sweeping the driving frequency of one transducer and detecting the vibrational response of the sample with the other. The sample and the upper ends of the tripod were placed inside a vertical tubular furnace, while the transducers remained outside the hot zone. A fused silica window, optically polished on both sides, was placed over the top of the furnace to allow LDI measurement of the resonance mode shapes at high temperatures. All measurements were performed under ambient atmosphere.

RUS spectra were collected while subjecting the sample to two separate temperature sequences. The stated temperatures for these sequences were measured using a thermocouple prior to correction using the calibration procedure described below. The first sequence was designed to follow the evolution of the resonance spectra near the ferroelectric transition. Spectra were acquired while heating the sample from 303 to 383~K in 20~K increments and from 388 to 703~K in 5~K increments, and while cooling the sample from 698 to 408~K in 5~K increments, from 403 to 373~K in 1~K increments, and from 363 to 303~K in 20~K increments. In the second sequence, spectra were acquired while heating the sample from 303 to 423~K in 60~K increments and from 453 to 1203~K in 30~K increments to investigate the elastic properties of the cubic phase over a wider temperature range. At each temperature, a settling time appropriate to the temperature increment was allowed before acquiring the spectrum to ensure thermal equilibration of the sample. Temperatures measured by the type-R thermocouple were corrected through linear calibration based on room temperature, the Curie temperature of pure Ni, and the $\alpha$--$\beta$ transition temperature of single-crystal quartz. Details of the temperature calibration are given in the Supplementary Material. All temperatures quoted hereafter are corrected values unless otherwise stated. The resonance frequency, $f$, and full widths at half maximum, $\Delta f$, were obtained by fitting the individual resonance peaks to an asymmetric Lorentzian function. Acoustic loss associated with each resonance mode was expressed as the inverse mechanical quality factor, $Q^{-1}=\Delta f/f$.

The RUS method determines elastic constants by minimizing the differences between the measured resonance frequencies and those calculated for a sample of known dimensions and density \cite{Torres2022}. Correct assignment of the measured frequencies to those calculated is essential, and is usually achieved by comparing the measured and calculated frequencies for an assumed set of elastic constants. After identifying the modes at a reference temperature, modes can be assigned at other temperatures by tracking the temperature evolution of individual resonance peaks. In the case of BaTiO$_3$, however, the discontinuous changes in the resonance spectra at the first-order ferroelectric transition make it difficult to track individual resonance peaks through the transition. Therefore, we measured the mode shapes using LDI at 434~K during cooling in the first temperature sequence to establish the mode assignments in the cubic phase. The LDI was mounted on an $XY$ stage above the fused silica window of the furnace. The spatial distribution of the normal component of displacement was measured by scanning a laser beam across the polished surface of the sample while exciting the sample at each resonance frequency. Individual modes were identified by comparing the measured and calculated mode shapes \cite{Ogi2002}. The mode assignments at 434~K were then used as the basis for tracking individual resonance peaks throughout the temperature range investigated within the stability field of the cubic phase.

Resonance frequencies and mode shapes were calculated using the Rayleigh--Ritz method with normalized Legendre polynomials up to degree 24, as base functions for the displacement field. The inverse calculations accounted for changes in the sample dimensions and density owing to thermal expansion. The dimensions at each temperature were calculated assuming isotropic thermal expansion relative to those at 298~K, by extrapolating the quadratic expression for the reported temperature dependence of the lattice parameter of cubic BaTiO$_3$ \cite{Shebanov1981}. The corresponding densities were calculated from the changes in volume, assuming constant mass. The two shear elastic constants, $C_{44}$ and $(C_{11}-C_{12})/2$, and the bulk modulus, $B=(C_{11}+2C_{12})/3$, were used as independent variables in the inverse calculations. Elastic constants were initially determined at 434~K, the temperature at which the mode assignments had been established using LDI. The temperature dependence of each elastic constant was then determined sequentially, starting from 434~K and using the elastic constants obtained at the preceding temperature as initial values for the next inverse calculation. Resonance peaks that could not be tracked unambiguously owing to avoided crossings were excluded from the inverse calculations.

\section{Results}
\begin{figure}
\includegraphics{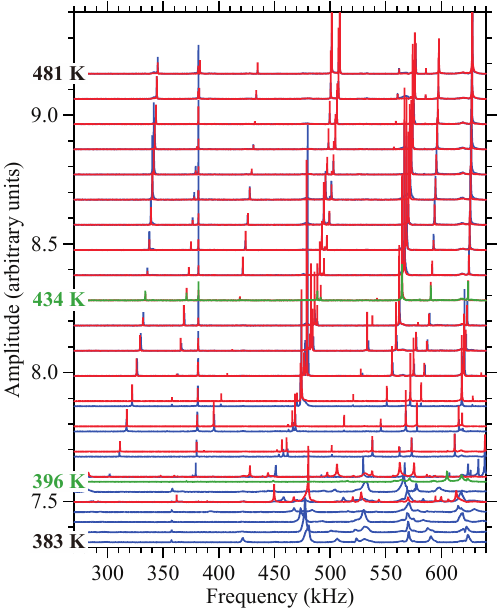}
\caption{Selected segments of RUS spectra for BaTiO$_3$ single crystal acquired during heating (red) and cooling (blue) between 383 and 481~K in the first temperature sequence. Individual spectra are displaced vertically in proportion to the temperature at which they were acquired.}
\label{Figure_ResonanceSpectra_aroundTc}
\end{figure}

Figure \ref{Figure_ResonanceSpectra_aroundTc} shows selected segments of the RUS spectra acquired during heating and cooling between 383 and 481~K in the first temperature sequence. The spectra acquired during heating and cooling are similar in the stability field of the cubic phase, with no significant thermal hysteresis in the temperature evolution of the resonance peaks. Therefore, only the data collected during cooling were used in the subsequent analysis of this temperature sequence. The resonance peaks became substantially broader at and below 396~K, indicating increased acoustic loss presumably associated with the development of a domain structure in the ferroelectric phase. The resonance frequencies also changed discontinuously at this temperature. Based on the changes in the resonance spectra, $T_{\rm c}$ for the present sample was taken to be 396~K.

\begin{figure}
\includegraphics{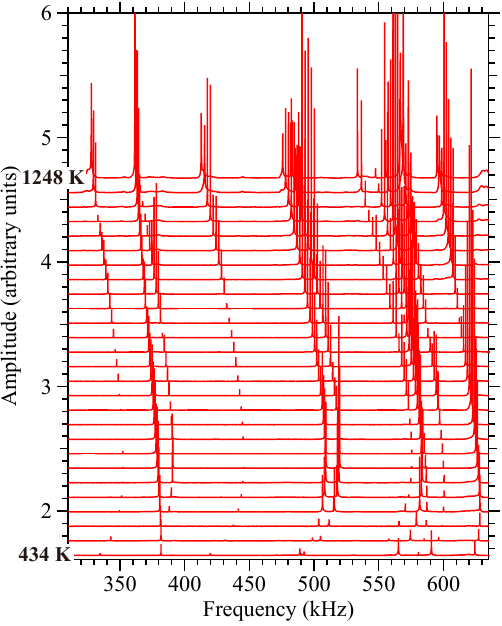}
\caption{Selected segments of RUS spectra for BaTiO$_3$ single crystal acquired during heating between 434 and 1248~K in the second temperature sequence. Individual spectra are displaced vertically in proportion to the temperature at which they were acquired.}
\label{Figure_ResonanceSpectra}
\end{figure}

Well-defined resonance peaks were observed throughout the temperature interval of 434--1248~K during heating in the second temperature sequence (Fig.~\ref{Figure_ResonanceSpectra}). At high temperatures, the resonance frequencies generally increased as the temperature decreased, but some resonance peaks shifted markedly to lower frequencies near $T_{\rm c}$. The extent of these shifts varied considerably from one resonance peak to another, suggesting substantial differences in the magnitude of precursor softening for the respective elastic constants.

\begin{figure}
\includegraphics{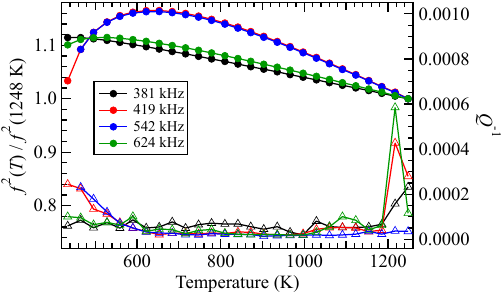}
\caption{Temperature dependence of the squared resonance frequencies (filled symbols), normalized to their values at 1248~K, and acoustic loss (open symbols) for four selected resonances during heating in the second temperature sequence. The frequencies indicated in the legend are those measured at 434~K.}
\label{Figure_TempDependence_SqfreqandInvQ}
\end{figure}

Figure~\ref{Figure_TempDependence_SqfreqandInvQ} shows the temperature dependence of $f^2$ and $Q^{-1}$ for four selected resonances, illustrating the differences in the extent of softening and the associated acoustic loss. The frequencies used to label the individual resonances are those measured at 434~K. Variations in $f^2$ with temperature primarily reflect changes in the elastic properties of the sample. The resonances at 419 and 542~kHz were characterized by pronounced softening upon approaching $T_{\rm c}$ during cooling, whereas the resonances were softened to a much lesser extent at 381 and 624~kHz. The former two resonances were characterized by an increase in acoustic loss as the temperature decreased to below $\sim$530~K, in contrast to the relatively small increase in acoustic loss for the latter two in the vicinity of $T_{\rm c}$. At temperatures close to 1200~K, some of the resonance peaks overlapped with background peaks arising from the measurement apparatus, leading to overestimation of the widths of the resonance peaks, and hence, of $Q^{-1}$. Thus, the apparent increase in $Q^{-1}$ at these temperatures is not intrinsic to the sample.

\begin{figure}
\includegraphics{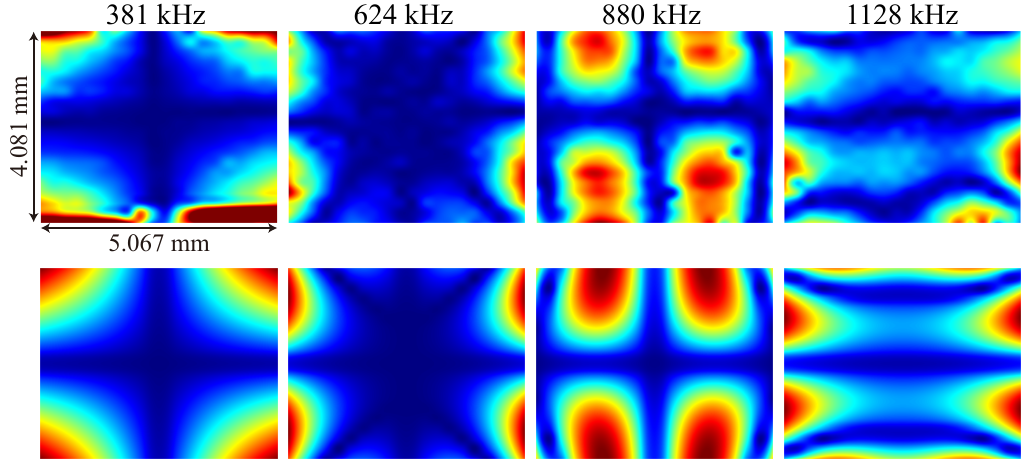}
\caption{Comparison of experimentally measured (top row) and calculated (bottom row) mode shapes for four selected resonances at 434~K. The measured resonance frequencies are indicated above the corresponding mode shapes.}
\label{Figure_LDIimages}
\end{figure}

Figure~\ref{Figure_LDIimages} demonstrates the close agreement between the measured and calculated mode shapes at 434~K for the resonances at 381, 624, 880, and 1128~kHz. From these comparisons, a total of 45 resonance modes were unambiguously identified at 434~K. The temperature evolution of the individual resonance peaks was then tracked following the procedure described in the Experimental Details. Of these, 31 resonance frequencies from the cooling part of the first temperature sequence and 35 from the heating part of the second temperature sequence were used in the inverse calculations to determine the elastic constants. The root-mean-square relative difference between the measured and calculated resonance frequencies was less than 0.2\% at all temperatures.

\begin{figure}
\includegraphics{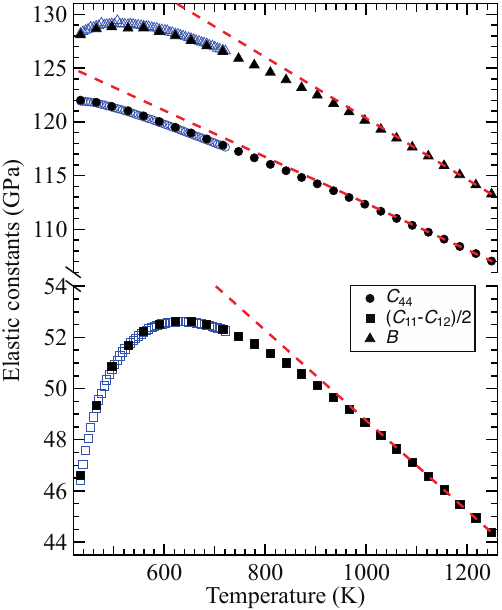}
\caption{Temperature dependence of the three independent elastic constants, $C_{44}$, $(C_{11}-C_{12})/2$, and $B=(C_{11}+2C_{12})/3$, of cubic BaTiO$_3$ obtained from RUS measurements during cooling in the first temperature sequence and heating in the second temperature sequence. The red dashed lines are extrapolations of linear fits to the RUS data between 1180 and 1250~K.}
\label{Figure_TempDependence_Cij}
\end{figure}

Figure~\ref{Figure_TempDependence_Cij} presents a comparison of the temperature dependence of the three independent elastic constants of cubic BaTiO$_3$, obtained from the two sets of RUS data. The excellent agreement between the results obtained during cooling in the first sequence (434--721~K) and heating in the second sequence (434--1248~K) over the temperature interval common to both sets of measurements demonstrates the reproducibility of the results and indicates that there is no significant thermal hysteresis associated with precursor elastic softening over this temperature interval. The observed temperature dependence is also consistent with that reported by Lee et al. \cite{Lee2019} from Brillouin scattering measurements. The temperature dependence of all three elastic constants is approximately linear near the upper limit of the investigated temperature interval. The high-temperature backgrounds were established by linear fitting of the three data points between 1180 and 1250~K; the red dashed lines in Fig.~\ref{Figure_TempDependence_Cij} indicate extrapolation of the fits to lower temperatures. With decreasing temperature, all three elastic constants exhibited systematic negative deviations from their respective linear backgrounds.

The extent of precursor softening can be quantified in terms of the deviation, $\Delta C$, of each elastic constant, $C$, from its high-temperature linear background, $C_{\rm BG}$:
\begin{equation}
    \Delta C=C-C_{\rm BG}.
\end{equation}
Figure~\ref{Figure_TempDependence_DeltaCij} shows the temperature dependence of $\Delta C/C_{\rm BG}$ for $C_{44}$, $(C_{11}-C_{12})/2$, and $B$, as well as for $C_{11}$ and $C_{12}$ derived from these three independent elastic constants. Notably, systematic negative deviations from the linear backgrounds became detectable at essentially the same temperature, $\sim$1100~K, for all the elastic constants, with similar magnitudes of relative softening in the initial stages (inset of Fig.~\ref{Figure_TempDependence_DeltaCij}). However, as the temperature decreased further, the extent of precursor softening differed substantially, being largest for $(C_{11}-C_{12})/2$ and relatively small for $C_{44}$. The behavior of $C_{12}$ is distinct from that of the other elastic constants in that the relative softening is maximal at $\sim$530~K and decreases as the temperature decreases further.

\section{Discussion}
\begin{figure}
\includegraphics{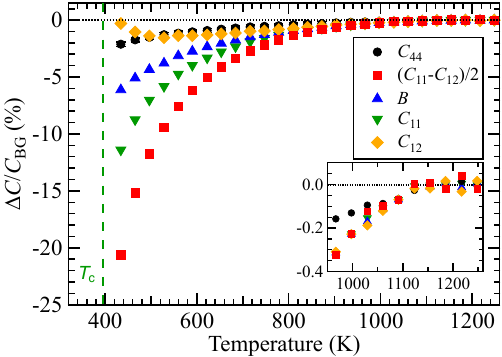}
\caption{Temperature dependence of normalized elastic anomalies, $\Delta C/C_{\rm BG}$, for cubic BaTiO$_3$, where $\Delta C=C-C_{\rm BG}$ and $C_{\rm BG}$ is the high-temperature linear background for each elastic constant. The inset shows an expanded view of the high-temperature data.}
\label{Figure_TempDependence_DeltaCij}
\end{figure}

Precursor softening becomes detectable at the same temperature for all the elastic constants, and the magnitude of the relative softening is similar in the initial stages (Fig.~\ref{Figure_TempDependence_DeltaCij}). Therefore, there is little evidence of anisotropy of precursor softening at high temperatures. The temperature at which precursor softening first becomes detectable, $\sim$1100~K, is substantially higher than the characteristic temperatures associated with the development of polar nanoclusters, based on other experimental techniques \cite{Burns1982,Dulkin2010,Ko2011,Pugachev2012,Aktas2013,Oh2018}. Notably, first-principles molecular dynamics simulations of cubic BaTiO$_3$ show evidence of local off-centering of the Ti ions at 800~K, where the characteristic features of the displacement distributions become less pronounced at 1200~K \cite{Zhao2022}. The precursor softening observed here may reflect the coupling of strain with local off-center displacements of the Ti ions at temperatures well above those at which polar nanoclusters have generally been detected experimentally.

Unlike the behavior at high temperatures, the anisotropy of precursor softening becomes increasingly pronounced near $T_{\rm c}$ (Fig.~\ref{Figure_TempDependence_DeltaCij}). The ferroelectric transition in BaTiO$_3$ is an improper ferroelastic transition. Classical Landau theory, within the mean-field approximation, predicts no precursor elastic softening for this transition in the cubic phase \cite{Carpenter1998}. Elastic anomalies can, however, arise from the coupling of strain with order-parameter fluctuations even in the absence of macroscopic polarization. $(C_{11}-C_{12})/2$ undergoes much greater precursor softening than $C_{44}$, hitherto attributed to the local tetragonal instability of the polar nanoclusters and the associated anisotropy of polarization fluctuations \cite{Ko2012,Oh2018,Lee2019}. Nevertheless, the relative magnitude of the elastic anomalies also depends on the electrostrictive coupling coefficients. Differences in these coefficients could produce pronounced anisotropy of precursor softening even in the absence of any preferred direction of local polarization.

\begin{figure}
\includegraphics{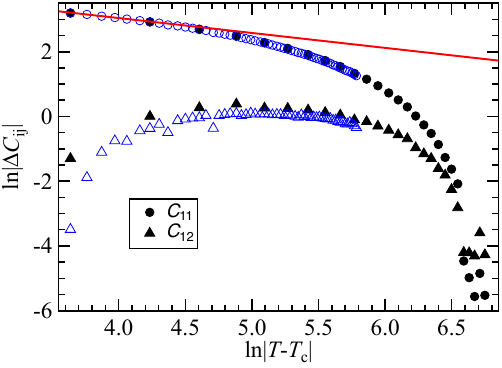}
\caption{Log--log plots of the magnitudes of the elastic anomalies, $|\Delta C_{11}|$ and $|\Delta C_{12}|$, against $T-T_{\rm c}$, with $T_{\rm c}=396$~K. The straight line is the fit of the power law $\Delta C_{11}=A_{11}(T-T_{\rm c})^{-\kappa}$ to the data collected during cooling from 454 to 434~K, giving $\kappa=0.46$.}
\label{Figure_lnplot}
\end{figure}

Elastic softening owing to the coupling of strain with order-parameter fluctuations prior to a phase transition is commonly described in terms of a power law of the form:
\begin{equation}
\Delta C_{ij}=A_{ij}(T-T_{\rm c})^{-\kappa},
\end{equation}
where $A_{ij}$ and $\kappa$ are material-dependent parameters \cite{Carpenter1998}. Figure~\ref{Figure_lnplot} shows how $|\Delta C_{11}|$ and $|\Delta C_{12}|$ change with $T-T_{\rm c}$ on a logarithmic scale. The data for $C_{11}$ fall approximately on a straight line close to $T_{\rm c}$, and fitting the data collected during cooling from 454 to 434~K in the first temperature sequence yielded $\kappa=0.46$. This value is larger than that obtained from elastic compliance data for ceramic BaTiO$_3$ ($\kappa\sim0.2$) \cite{Cordero2023}, but is close to the lower limit of 0.5 predicted for precursor softening owing to the coupling of strain with order-parameter fluctuations \cite{Carpenter1998}. Therefore, the temperature dependence of $\Delta C_{11}$ near $T_{\rm c}$ is consistent with softening owing to the coupling of strain with order-parameter fluctuations. However, the anomaly in $C_{12}$ follows a very different temperature dependence. Coupling of volume strain with the square of the order parameter alone would produce identical anomalies in $C_{11}$ and $C_{12}$ without affecting the shear elastic constants \cite{Carpenter1998}. The contrasting temperature dependence of $\Delta C_{11}$ and $\Delta C_{12}$ and the substantial softening of $(C_{11}-C_{12})/2$ indicate that coupling to shear strains contributes significantly to the elastic anomalies in cubic BaTiO$_3$.

\begin{figure}
\includegraphics{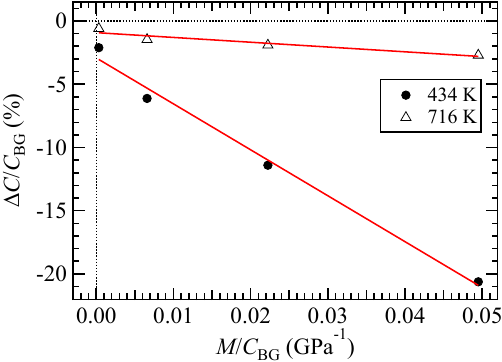}
\caption{Normalized elastic anomaly, $\Delta C/C_{\rm BG}$, versus $M/C_{\rm BG}$ at 434 and 716~K for $C_{44}$, $(C_{11}-C_{12})/2$, $B$, and $C_{11}$, where $M$ represents the dimensionless coefficient determined from the electrostrictive coupling coefficients given by Onuki \cite{Onuki2026}. The solid red lines represent linear fits to the experimental data, and the dotted lines indicate zero values on both axes.}
\label{Figure_Comparison_DeltaCandM}
\end{figure}

This raises the question of whether differences in the electrostrictive coupling coefficients can account for the relative magnitudes of the elastic anomalies. Based on Ginzburg--Landau theory, Onuki \cite{Onuki2026} recently derived expressions for the elastic anomalies associated with polarization fluctuations in cubic BaTiO$_3$ near $T_{\rm c}$. In the low-frequency limit, the elastic constants are given by:
\begin{equation} C_{ij}=c_{ij}-M_{ij}I_{\rm e}A^{-1/2}, \end{equation}
where $c_{ij}$ are the bare elastic constants, $I_{\rm e}A^{-1/2}$ is a factor arising from correlation between polarization fluctuations and is common to all elastic constants, and $M_{ij}$ are dimensionless coefficients that depend on the electrostrictive coupling coefficients. Assuming that the high-temperature linear backgrounds determined herein represent the bare elastic constants, the contribution of electrostrictive coupling to $\Delta C/C_{\rm BG}$ should scale with $M/C_{\rm BG}$ at any given temperature. Figure~\ref{Figure_Comparison_DeltaCandM} compares the experimentally determined values of $\Delta C/C_{\rm BG}$ with the corresponding values of $M/C_{\rm BG}$ calculated using the coefficients reported by Onuki for $C_{44}$, $(C_{11}-C_{12})/2$, $B$, and $C_{11}$. The data for $C_{12}$ are not included in this comparison because to assess the predicted stiffening, the background must account for the softening observed at higher temperatures. The approximately linear relationship between the two quantities at 434~K suggests that differences in the electrostrictive coupling coefficients account for much of the anisotropy of precursor softening near $T_{\rm c}$. The persistence of a similar correlation at 716~K is notable, as it lies well outside the temperature range over which the power-law behavior of $\Delta C_{11}$ is observed. The influence of electrostrictive coupling on the elastic properties of cubic BaTiO$_3$ thus appears to extend well beyond the immediate vicinity of the ferroelectric transition.

Despite the approximately linear relationships in Fig.~\ref{Figure_Comparison_DeltaCandM}, Eq.~(3) alone does not account for all features of the observed precursor softening. If the high-temperature linear backgrounds accurately represent the bare elastic constants and the elastic anomalies arise entirely from the mechanism described by Eq.~(3), the linear fits to the data at 434 and 716~K would pass through the origin. The nonzero intercepts suggest an additional contribution to precursor softening. Further evidence comes from the temperature dependence of $C_{12}$. The negative value of $M_{12}$ implies that its contribution to $\Delta C_{12}$, as described by Eq.~(3), should be positive rather than negative. This is consistent with the decrease in the magnitude of precursor softening of $C_{12}$ near $T_{\rm c}$ but does not account for the softening at higher temperatures. The maximum magnitude of the relative softening at $\sim$530~K (Fig.~\ref{Figure_TempDependence_DeltaCij}) may reflect a change in the balance between the contributions of stiffening and softening. The order--disorder and displacive characteristics of the ferroelectric transition in BaTiO$_3$ are relevant in determining the origin of the additional softening \cite{Zalar2003,Senn2016}. Recent calculations of phonon dispersion in cubic BaTiO$_3$ suggest that anomalies in the acoustic phonon dispersion arise from anharmonic coupling between the soft optic and acoustic modes \cite{BussmannHolder2026}. Such coupling may also contribute to the precursor elastic softening observed here. Moreover, the electrostrictive coupling coefficients themselves may vary with temperature. Therefore, the temperature dependence of the electrostrictive coupling coefficients and the influence of lattice dynamics on the elastic properties must be better understood to quantify the evolution of the elastic anomalies over the entire temperature interval of precursor softening.

The correlation between the variation in acoustic loss and the temperature range over which electrostrictive coupling contributes significantly to the elastic anomalies should be further examined. The increase in acoustic loss accompanying precursor softening observed by Brillouin scattering has previously been attributed to electrostrictive coupling with relaxing polarization fluctuations \cite{Ko2008,Ko2011}. Although the magnitude of the acoustic loss depends on the relationship between the measurement frequency and relaxation time, the acoustic loss associated with individual resonance modes may also reflect differences in the electrostrictive coupling coefficients \cite{Onuki2026}. The calculated contributions of individual elastic constants to the resonance frequencies indicate that the resonances at 419 and 542~kHz are dominated by $(C_{11}-C_{12})/2$ (98\% and 96\%, respectively), whereas those at 381 and 624~kHz are dominated by $C_{44}$ (98\% and 81\%, respectively). The much greater increase in acoustic loss for the former two resonances than for the latter two (Fig.~\ref{Figure_TempDependence_SqfreqandInvQ}) is consistent with the relative magnitudes of precursor softening of the two shear elastic constants. Interestingly, the temperature at which the increase in acoustic loss first becomes apparent ($\sim$530~K) coincides approximately with the temperature at which the magnitude of the relative softening of $C_{12}$ reaches a maximum and with the upper limit of the temperature range over which the softening of $C_{11}$ is approximately consistent with the power law (Figs.~\ref{Figure_TempDependence_DeltaCij} and \ref{Figure_lnplot}). The changes in both the elastic constants and acoustic loss at $\sim$530~K suggest that electrostrictive coupling contributes significantly to the elastic anomalies below this temperature. Collectively, the elastic and anelastic properties provide evidence that electrostrictive coupling is a major, though not necessarily the only, mechanism for precursor softening in cubic BaTiO$_3$.

\section{Conclusions}
All three independent elastic constants of cubic BaTiO$_3$ were determined by RUS over the temperature range of 434--1248~K. By establishing the linear temperature dependence of each elastic constant at high temperatures, we quantified the extent of precursor softening in the individual elastic constants. One principal finding is that precursor softening extends to temperatures as high as $\sim$1100~K, well above those generally associated with the development of polar nanoclusters. This observation suggests that the elastic constants are sensitive to local polar displacements at temperatures considerably higher than those at which spatially correlated polar structures have generally been detected experimentally. Although the onset temperatures and initial magnitudes of relative softening are essentially the same for all elastic constants, marked differences develop as the temperature decreases. Notably, the softening associated with tetragonal or orthorhombic shear strains, as represented by $(C_{11}-C_{12})/2$, becomes much greater than that associated with rhombohedral shear strains, as represented by $C_{44}$.

The anisotropy of precursor softening is largely attributable to differences in the electrostrictive coupling coefficients. This interpretation is further supported by the variations in acoustic loss associated with resonance modes dominated by the two shear elastic constants. The coincidence of the onset of a marked increase in acoustic loss with the maximum relative softening of $C_{12}$ at $\sim$530~K suggests that electrostrictive coupling contributes strongly to the elastic anomalies below this temperature. Collectively, the results indicate that electrostrictive coupling is a major mechanism for precursor softening in cubic BaTiO$_3$, but that it does not necessarily account for the full extent of softening observed here. The temperature dependence of the electrostrictive coupling coefficients and the contributions to precursor softening associated with the order--disorder and displacive components of the transition must be better understood to develop a quantitative description of the evolution of the elastic anomalies from the onset of precursor softening to the ferroelectric transition.

\begin{acknowledgments}
This work was supported by JKA and its promotion funds from KEIRIN and Auto Race.
\end{acknowledgments}

\bibliography{references}
\clearpage

\end{document}